\documentclass{iau}

\usepackage{amsmath}
\usepackage{graphicx}
\usepackage{multirow}
\newcommand{\acyg}{$\alpha$~Cygni}
\newcommand{\lsun}{$L_{\odot}$}

\newcommand{\logl}[2]{log\,($L$/\lsun$)#1#2$}
\newcommand{\logt}[2]{log\,$T_{\rm eff}#1#2$}

\begin{document}

\lefttitle{Michalis Kourniotis, et al.}
\righttitle{Variability of Galactic blue supergiants}

\jnlPage{1}{7}
\jnlDoiYr{2025}
\doival{10.1017/xxxxx}

\aopheadtitle{Proceedings IAU Symposium}
\volno{402}
\editors{A. Wofford,  N. St-Louis, M. Garcia \&  S. Simón-Díaz, eds.}

\title{Variability of Southern Blue Supergiants with TESS}

\author{Michalis Kourniotis$^1$, Lydia S. Cidale$^{2,3}$, Michaela Kraus$^{1}$,\\Matias A. Ruiz Diaz$^{2,3}$, Aldana Alberici Adam$^{2,3}$}

\affiliation{Astronomical Institute, Czech Academy of Sciences, Fri\v{c}ova 298, 251\,65 Ond\v{r}ejov, Czech Republic}
\affiliation{Instituto de Astrof\'{\i}sica La Plata, CCT La Plata, CONICET-UNLP, Paseo del Bosque S/N, B1900FWA, La Plata, Argentina}
\affiliation{Departamento de Espectroscop\'{\i}a, Facultad de Ciencias Astron\'omicas y Geof\'{\i}sicas, Universidad Nacional de La Plata (UNLP), Paseo del Bosque S/N, B1900FWA, La Plata, Argentina}

\begin{abstract}
The photometric variability of massive stars provides the opportunity to study the dynamics in their interior and atmosphere, in turn assisting in characterizing their evolutionary stage. We explore correlations between the stellar parameters of blue supergiants (BSGs) in the Galaxy and their variability properties assessed with the Transiting Exoplanet Survey Satellite (TESS). We explored the time and frequency domain of 41 stars, including also  modeling of their stochastic low-frequency (SLF) variability. We report a positive trend between the light curve amplitude and \logl{}{}, with the less luminous stars displaying frequencies that can be interpreted as rotationally induced. The more luminous BSGs are mixed with pulsators of the \acyg~class, which display diverse and/or time-variant photometric properties. A significant positive trend is also found between the SLF variability amplitude and \logt{}{}, highlighting an influential role of the stellar age on the emergence of the ambiguous signal beyond the main sequence. Notably, the \acyg~variables display a suppressed SLF variability, which may mirror their rather advanced stage as post-red supergiants.
\end{abstract}


\maketitle

\section{Introduction}

The class of blue supergiants (BSGs) consists of objects that span an appreciable fraction of the massive star lifetime
between the main sequence and the pre-supernova stages. The observed population statistics of BSGs \citep[e.g.][]{2014A&A...570L..13C}, however, contradict the expectations of the standard evolutionary theory \citep{2024ApJ...967L..39B}, highlighting the
need to revisit the origin and evolutionary state of these objects. In support of the latter aim, the study of BSG variability provides
robust diagnostics of the stellar structure and wind, setting valuable constraints on the physics of the post-main-sequence evolution and facilitating the classification of the respective counterparts. Motivated by this potential, we conducted a variability study of
Galactic B-type BSGs and explored associations between their well-determined physical parameters and the features
of their time and frequency domain.

\section{Methodology}

We undertook a study of 41 BSGs in the Galaxy with determined spectroscopic parameters \citep{2010MNRAS.404.1306F} using TESS data from sectors $5-66$ \citep{2015JATIS...1a4003R}. Both pre-processed (PDCSAP) and our own extracted/corrected fluxes were explored, taking into account possible contamination effects in the TESS aperture. The light curves were de-trended and
normalized, and consecutive sectors were joined into larger observing windows. The entirety of the studied data are available on the Zenodo repository.\footnote{ \url{https://doi.org/10.5281/zenodo.15106993}}

We described the time domain of the stars by means of three statistical measures: the
standard deviation $\sigma$, the coherency parameter ($\psi^2$), and the skewness, to
assess the degree of scatter, stochasticity, and asymmetry of the light curves. In the frequency domain, we extracted prominent frequencies via an iterative pre-whitening process and modeled the background signal --so called stochastic low-frequency (SLF) variability-- that manifests ubiquitously in all amplitude spectra. The luminosities of the stars were calculated from the modeling of their spectral energy distribution.
We assessed correlations between the variability and stellar parameters by calculating the Pearson's correlation coefficient $r$, with a $p-$value significance.

\section{Results}

\begin{figure}
\centering
\includegraphics[scale=.3]{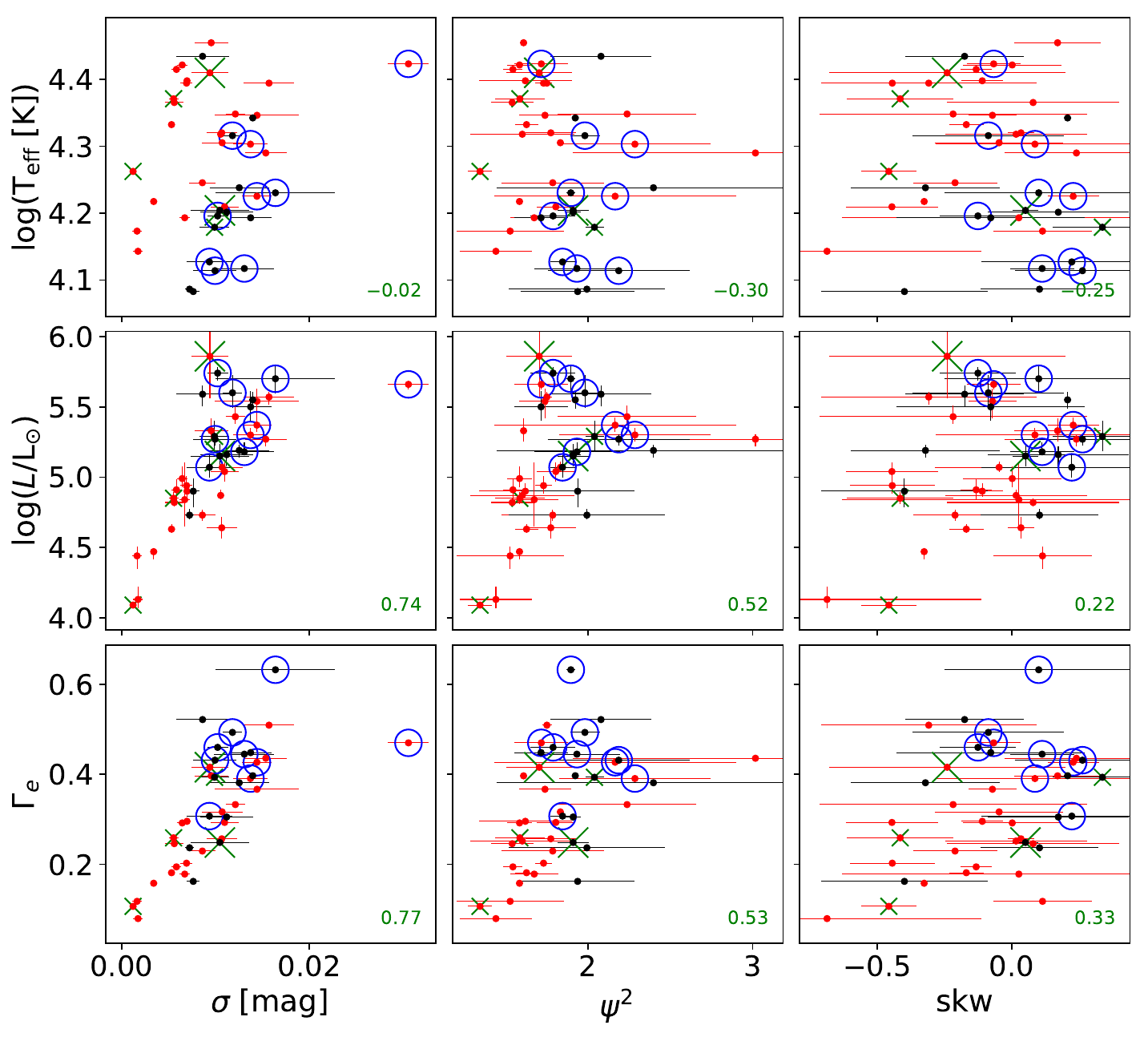}
\caption{Stellar parameters of the sample BSGs against their time-domain statistics. Red points indicate the candidate rotating variables; the outer circles the \acyg~ones. Taken from \cite{2025A&A...697A.152K}.}
\label{fig1}
\end{figure}

We found a strong positive correlation between $\sigma$ and \logl ($r=0.74$, $p<0.0001$); the more luminous BSGs display greater variability amplitudes
(Fig. \ref{fig1}). The frequencies of the less massive stars comply with their
rotational periods (red markers; Fig. \ref{fig1}), attributing their variability to surface spots or clumped winds. A positive correlation is also seen between $\psi^2$ and \logl ($r=0.52$, $p<0.001$), indicating that the more luminous variables possess smooth light curves with a higher degree of coherency (yet with larger fluctuations across the different sectors) compared to less luminous objects. The positive trend between the Eddington factor $\Gamma_{e}$ and the skewness ($r=0.33$, $p=0.04$) implies
that younger and less massive BSGs display short-term brightening, being indicative of wind, line-driven, instabilities \citep{2021A&A...648A..79K}. Less bound to the above trends are several of the \acyg~variables (outer circles; Fig. \ref{fig1}), stars widely claimed to be post-red supergiants (post-RSGs). The irregularity in their light curves follows the inhomogeneity in the excitation mechanisms of their pulsations, these including oscillatory convection modes and radial strange modes \citep{2013MNRAS.433.1246S}. 

\begin{figure}
\centering
\includegraphics[scale=.3]{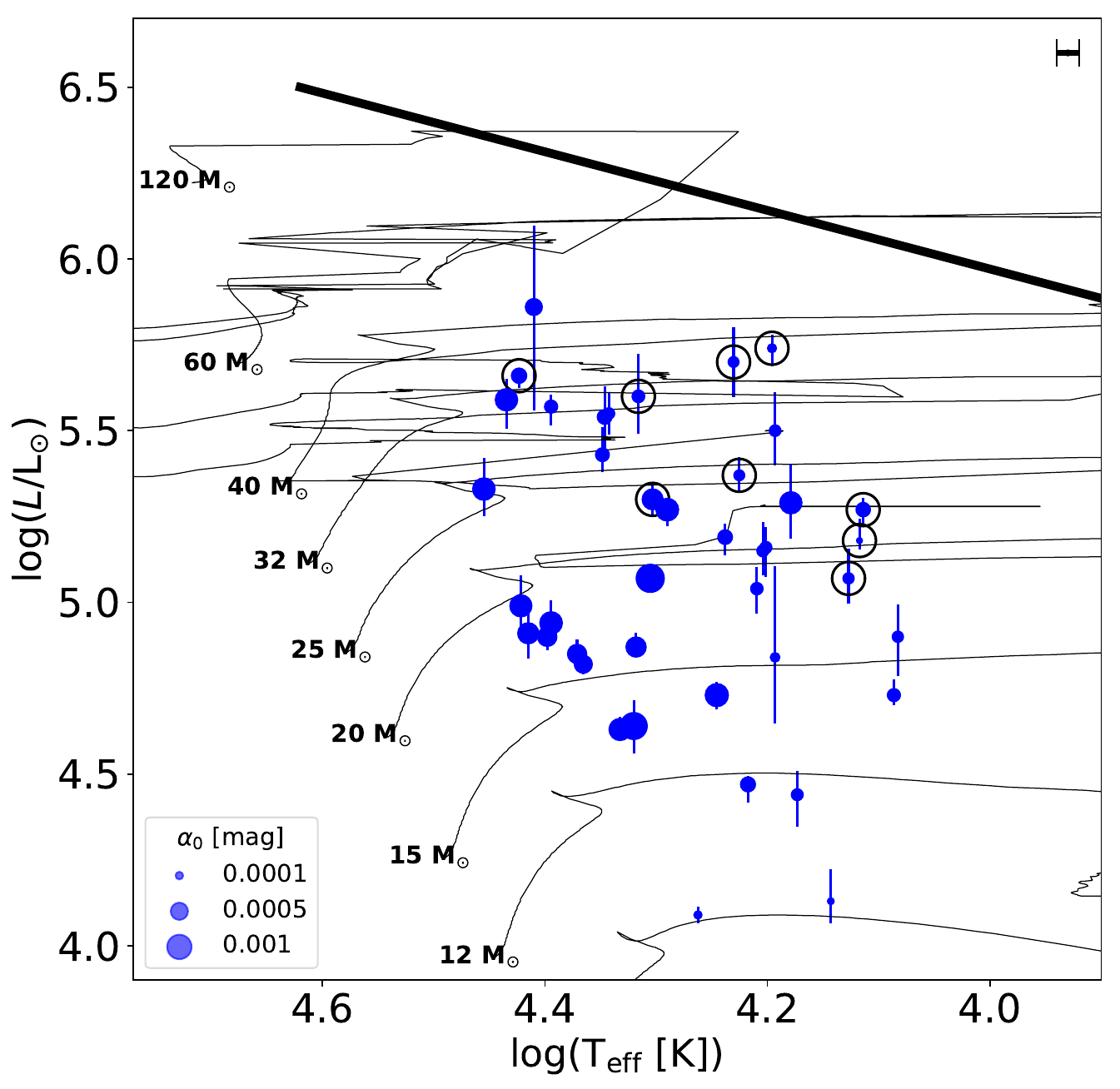}
\caption{Hertzsprung–Russell diagram for rotating massive stars at solar metallicity \citep{2012A&A...537A.146E}. The marker size of our sample stars is proportional to the SLF variability amplitude. Taken from \cite{2025A&A...697A.152K}.}
\label{fig2}
\end{figure}

We locate our studied objects in the Hertzsprung–Russell diagram (Fig. \ref{fig2}) and superimpose them on models of stellar evolution at solar metallicity \citep{2012A&A...537A.146E}.
The \acyg~variables are in good agreement with their definition of post-RSGs, meaning they span tracks that suggest blueward evolution ($5.0\lesssim{\rm log}(L/$\lsun$)\lesssim5.8$). We report a significant trend between the SLF variability amplitude $\alpha_{0}$ and \logt{}{} ($r=0.59$, $p<0.0001)$, showing that the background signal is pronounced at the
earlier stages of evolution and drops as the stars age.

\section{Discussion and Concluding Remarks}

Our study of post-main-sequence BSGs \citep{2025A&A...697A.152K} complements studies on earlier-type objects \citep{2020A&A...640A..36B,2024ApJS..275....2S} showing that the SLF variability is amplified at or shortly after the end of the main-sequence phase. Less plausible is the scenario that the signal is generated by subsurface convection zones driven by the iron opacity
peak, as it would raise expectations for amplification towards the upper cool evolutionary diagram \citep{2021ApJ...915..112C} which, however, does not comply with the current picture (Fig. \ref{fig2}). On the other hand, when confining ourselves to lower luminosities that exclude the \acyg~variables, we found a weak positive
trend between $\alpha_{0}$ and the stellar luminosity/mass \citep[see Fig. 10 in][]{2025A&A...697A.152K}. The latter trend is similar to that of BSGs in the Large Magellanic Cloud \citep{2019NatAs...3..760B}, attributing 
the debated signal possibly to a metallicity-independent mechanism.

To improve mapping of the BSG variability across the evolutionary diagram, an exploration of a large statistical sample using machine
learning is ongoing (Kourniotis et al. in prep.).

\begin{acknowledgements}
Funded by the European Union (Project 101183150 -- ``OCEANS'') and the Czech Science Foundation (GAČR grant number 25-17532S). LC acknowledges financial support from CONICET (PIP 1337) and the University of La Plata (Programa de Incentivos 11/G160). The Astronomical Institute Ondřejov is supported by RVO:67985815. MRD and AAA acknowledge support from a CONICET fellowship.
\end{acknowledgements}

\end{document}